\documentclass{appolb}
\usepackage{graphicx}
\usepackage{hyperref}
\usepackage{orcidlink}

\preprint{}

\begin{document}
\title{Higgs spectral density from lattice simulations%
\thanks{Presented at QCHS 2026}%
}
\author{Georg Wieland\,\orcidlink{0009-0003-1777-4563}, Axel Maas\,\orcidlink{0000-0002-4621-2151}, Sofie Martins\,\orcidlink{0000-0001-5428-8925}
\address{Institute of Physics, NAWI Graz, University of Graz, Universitätsplatz 5, 8010 Graz, Austria}
}
\maketitle
\begin{abstract}
We investigate the spectral density of the physical Higgs boson on the lattice employing a proxy theory to the weak Standard Model with vectorial leptons and vanishing Yukawa couplings. To respect gauge invariance, we build a composite lattice operator for the physical Higgs in accordance with the Fr\"ohlich-Morchio-Strocchi mechanism and extract its Gaussian smeared spectral density. We find agreement of our lattice results with analytical calculations from augmented perturbation theory, providing evidence for a consistent description of weak physics within the Fr\"ohlich-Morchio-Strocchi framework.
\end{abstract}

\section{Introduction}

The Higgs boson and its role in electroweak physics is remarkably well described using perturbative calculations, assuming that the elementary states correspond to the physical degrees of freedom. This appears at first puzzling as gauge invariance requires that physical states need to be described by composite operators, similar to hadrons in QCD. On a more fundamental level, Elitzur's theorem states that a local gauge symmetry can never be spontaneously broken, adding to this puzzle~\cite{Maas:2017wzi}.

The Fr\"ohlich-Morchio-Strocchi~(FMS) mechanism~\cite{Frohlich:1980gj} resolves this puzzle by predicting a one-to-one correspondence between elementary and physical degrees of freedom. This is due to the special symmetry structure of the weak sector mapping states classified under the local SU(2)~gauge symmetry to states classified under the global SU(2)~custodial symmetry. The states with global quantum numbers are necessarily composite, which in general requires non-perturbative methods. Nevertheless, in the presence of a Brout-Englert-Higgs~(BEH) effect, analytical calculations are still possible collected under the term Augmented Perturbation Theory~(APT)~\cite{Maas:2017wzi,Maas:2020kda,Dudal:2020uwb,Maas:2024hcn}.

To test the FMS mechanism on a quantitative level, we aim to compare non-perturbative lattice simulations with APT results. Therefore, we simulate an SU(2)~scalar-fermion-gauge system on the lattice using vectorially coupled Wilson fermions as a proxy theory to the weak Standard Model. For now, we set Yukawa couplings to zero and thus only include gauged fermions dynamically. We simulate the theory using the \texttt{HiRep} code~\cite{DelDebbio:2008zf, Hansen:2017mrt, Drach:2025eyg}. For more details on the theory and lattice setup, we refer to~\cite{Maas:2026dlq}.

With an active BEH effect, spectroscopy results indeed favor a description of weak physics in terms of the FMS mechanism~\cite{Maas:2026dlq}. Starting from QCD-like dynamics, we find a novel, yet unknown mechanism that predicts the BEH effect as a dynamical consequence of the introduction of light fermions~\cite{Maas:2026wtn}. Lattice simulations also allow us to extract further dynamical observables such as PDFs~\cite{Jenny:2026hav} and spectral densities. 

Here, we would like to provide a brief update on some of our recent lattice results on the latter for the physical Higgs and compare them to APT calculations. Overall, we find good agreement, indicating that non-perturbative effects are small and providing further evidence for the FMS mechanism.

\section{Lattice methods and results}

A comparison between APT and lattice simulations requires accounting for systematic uncertainties associated with both approaches. While the analytical approach has systematic uncertainties associated with perturbation theory, the lattice result will be affected by the necessity to use vectorial fermions, operator choice and ground state overlap, finite-volume, and discretization effects. A useful quantity to compare  and test the reliability of both approaches for experimentally relevant setups are spectral densities, which can show bound states and threshold effects.

In lattice simulations, we cannot compute the spectral density directly, because the finite volume enforces discrete energy levels and renders the inverse Laplace transform of the correlation function
\begin{equation}
C(t) = \int_0^{\infty}\mathrm{d}E\,\rho_{L}(E)e^{-tE}
\end{equation}
an ill-posed problem. An established lattice technique circumventing this problem is the HLT~method~\cite{Hansen:2019idp}, which allows the computation of a smeared spectral density 
\begin{equation}
\hat{\rho}_{L}(\sigma, E_{\star})=\int_0^{\infty}\mathrm{d}E\,\Delta_{\sigma}(E_{\star},E)\rho_{L}(E)\,,
\end{equation}
where~$\Delta_{\sigma}$ is a Gaussian convolution kernel with smearing width~$\sigma$.

While the extrapolation to infinite volume and zero smearing width of the lattice result is technically challenging, we can conversely compute the smeared analytical APT result~\cite{Maas:2020kda} and compare directly to the not extrapolated lattice result.

\begin{figure}
\centerline{%
\includegraphics[width=0.99\textwidth]{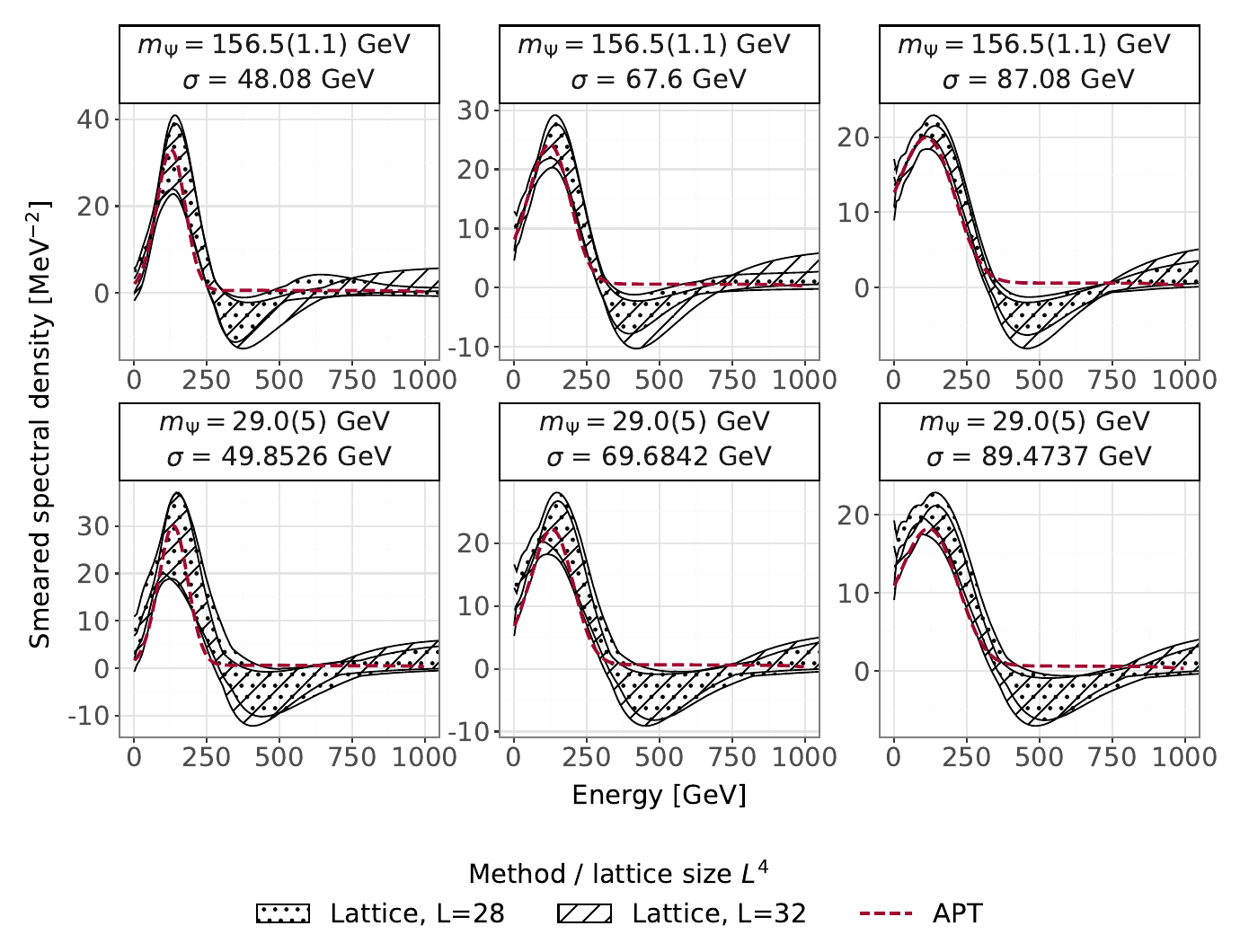}}
\caption{Gaussian smeared spectral density of the physical Higgs for two ensembles. Top and bottom row show the results for different fermion masses~$m_\Psi$, see~\cite{Maas:2026dlq}. The individual plots in every column correspond to different smearing widths~$\sigma$. The dashed red curves represent the smeared analytical APT result.}
\label{fig}
\end{figure}

Fig.~\ref{fig} shows the smeared spectral density computed from APT (red dashed line) and the lattice results (patterned ribbons). The ribbons capture both statistical uncertainties originating from the scalar lattice correlation function and systematic uncertainties due to the approximation of the smearing kernel in HLT, which are essentially finite-time effects. Nevertheless, the plot demonstrates that the estimates show negligible finite-volume effects, both for heavy and light fermions. The smearing widths are chosen such that they are substantially smaller than the mass of the scalar at~$m_{0^+} \approx 126~\mathrm{GeV}$, but also~$\sigma L >  2$. The results for a stable Higgs show good agreement between the lattice results and APT. Therefore, we conclude that in this regime we can control systematic uncertainties.

\section{Conclusions}

Our results support APT as a suitable approach to weak physics, in particular in situations yet inaccessible to lattice calculations. It can therefore be used to investigate the, so far hidden, internal structure of Standard Model particles. In the future, we will further test the mechanism in different parameter regimes and by including Yukawa interactions in our lattice simulations.

\section*{Acknowledgments}

We would like to thank Martin Hansen for helpful discussions. This research was funded in whole or in part by the Austrian Science Fund~(FWF) [\href{https://www.fwf.ac.at/en/research-radar/10.55776/PAT6443923}{10.55776/PAT6443923}]. The computational results have been achieved using the Austrian Scientific Computing~(ASC5) infrastructure and the Graz Scientific Cluster~(GSC1). The authors acknowledge support from the European Union~(EU) COMETA COST Action~(\href{https://www.cost.eu/actions/CA22130}{CA22130}).

\bibliographystyle{JHEPnotitle}
\bibliography{main}
\end{document}